\documentclass[11pt]{article}
\usepackage[a4paper,margin=28mm]{geometry}
\usepackage{float}
\usepackage{amsmath,amssymb,amsthm,mathtools,natbib,pgfplots}
\pgfplotsset{compat=1.18}
\usepackage[colorlinks,citecolor=blue,linkcolor=blue,urlcolor=blue]{hyperref}
\hypersetup{pdftitle={Efficiency and Fairness in Cost Sharing: Resolving Moulin's Conjectures},pdfauthor={Martin Egozcue},pdfkeywords={cost sharing, guaranteed surplus, voluntary participation, ranking, curvature}}
\newtheorem{theorem}{Theorem}\newtheorem{lemma}{Lemma}\newtheorem{corollary}{Corollary}
\title{Efficiency and Fairness in Cost Sharing: Resolving Moulin's Conjectures}
\author{Mart\'in Egozcue\\[3pt]\small Universidad Cat\'olica del Uruguay (UCU), Sede Punta del Este\\\small University of Montevideo, Uruguay}\date{December 2026}
\newcommand{\SER}{\mathrm{SER}}
\begin{document}\maketitle
\begin{abstract}
How does technological curvature affect the efficiency and fairness of cost-sharing mechanisms? We resolve four conjectured comparisons and properties posed by Moulin (2008, 2010). For serial cost sharing, concave marginal cost guarantees at least the quadratic benchmark, whereas convex marginal cost guarantees at most that benchmark. For residual-star cost sharing, voluntary participation and ranking hold for every real power exponent greater than one and every population size of at least two. We also resolve the lower-bound question in Problem 11269(c) of the American Mathematical Monthly and strengthen ranking by a quantitative payment-gap inequality. An integral representation provides a common language for the two mechanisms. An appendix documents the AI-assisted proof development.
\end{abstract}
\noindent\textbf{Keywords:} cost sharing; guaranteed surplus; voluntary participation; ranking; curvature.\\
\textbf{JEL:} C60, C72, D60, D63.
\section{Introduction}
How should the cost of a shared service be allocated when efficiency, budget balance, voluntary participation and the ordering of individual payments all matter? Consider users of a common production facility or infrastructure whose demands jointly determine total cost. When marginal cost increases with aggregate demand, the payment assigned to each user affects not only the distribution of the financial burden but also the incentives to consume. A rule that recovers production costs need not induce efficient demands, and a rule that induces efficient demands need not recover costs exactly. Understanding the guarantees offered by alternative rules is therefore essential to evaluating their suitability for a given technology.

Two mechanisms studied by Herv\'e Moulin illustrate this tension. Serial cost sharing balances the budget, but equilibrium demands may fail to maximize total surplus. Residual-star cost sharing, by contrast, induces efficient equilibrium demands under differentiable convex costs, while allowing budget imbalance. The latter mechanism raises two additional questions: can an agent secure nonnegative utility by participating, and does an agent with a larger demand necessarily face a larger payment? These requirements, known as voluntary participation and ranking, respectively, provide distinct tests of the economic acceptability of the mechanism.

For serial cost sharing, \citet{serial} studies the guaranteed surplus, defined as the worst ratio of equilibrium surplus to efficient surplus across admissible utility profiles and equilibria with positive efficient surplus. With quadratic costs, the guarantee for $n$ agents is $1/K_n$, where $K_n=\sum_{k=1}^n(2k-1)^{-1}$. In Remark 2 (p.~393), Moulin conjectures that this benchmark is a lower bound when marginal cost is concave and an upper bound when marginal cost is convex. His sufficient bounds involve restrictions on marginal-cost elasticity. The conjectured comparisons ask whether the shape of marginal cost alone suffices to determine the direction of the welfare comparison.

For residual-star cost sharing, \citet{moulin} establishes sufficient conditions for voluntary participation and ranking. In Section 7.1 (p.~121), he asks whether both properties hold for all power costs $C(t)=t^p$, where $t$ is aggregate demand and $p>1$. An earlier extended abstract by \citet{early} also conjectures both properties for positive generalized polynomials. The sufficient range $p\ge n-2$ leaves open a substantial interval of real exponents as the population grows. Resolving this question matters because power technologies encompass both concave and convex marginal costs, with the quadratic technology at their boundary. A result valid throughout this family would remove a restriction on the applicability of the mechanism, without eliminating its separate budget-balance and entry-incentive concerns.

\textbf{The contribution of this paper is fourfold.} First, we resolve both serial cost-sharing conjectures without imposing elasticity restrictions. We show that the quadratic benchmark is sharp over each of the two marginal-cost curvature classes. The central argument combines weighted Cauchy--Schwarz with truncation of demand partitions, yielding a cumulative inequality that transfers the quadratic comparison to monotone curvature.

Second, we establish voluntary participation and ranking for the residual-star mechanism for every population size and every real power exponent greater than one. We further strengthen ranking: the difference between the payments of two agents is at least the difference between the costs of serving their respective demands in isolation. The result thus provides a quantitative guarantee rather than merely an ordering of payments.

Third, we resolve the lower-bound question in Problem 11269(c) of the American Mathematical Monthly, whose published solution left the intermediate noninteger exponents unresolved \citep{monthly}. We prove a stronger, translated-power inequality by combining a Laplace representation, a comparison of successive exponential arrival times and induction on the exponent. This inequality supplies the participation result, while a related positivity argument supplies the quantitative ranking bound.

Fourth, we bring the two mechanisms into a common curvature-based framework and extend the residual-star guarantees to positive combinations of shifted power costs, including a nonnegative linear component. For such technologies with all exponents on the same side of two, we obtain simultaneous conclusions about the serial efficiency benchmark and residual-star participation and ranking. The common integral representation clarifies why the direction of the serial welfare comparison depends on curvature, whereas the residual-star guarantees persist across both power-cost regimes. It does not assert that either mechanism dominates the other or that both proofs follow from a single positivity theorem.

\textbf{The remainder of the paper is organized as follows.} Sections 2--4 introduce the serial model, derive the quadratic benchmark and establish the two efficiency comparisons. Section 5 introduces the residual-star mechanism and its participation and ranking requirements. Section 6 formulates and proves the shifted subset-sum inequality, and Section 7 applies it to the economic conjectures and the quantitative ranking bound. Section 8 discusses the economic implications, and Section 9 develops the common curvature representation and the extension to shifted power mixtures. Section 10 concludes. Appendix A documents the anatomy of the AI-assisted proof development for both investigations.
\section{Serial cost sharing: model and reduction}
Let $C:[0,\infty)\to[0,\infty)$ be increasing (in the weak sense), convex and continuously differentiable, with $C(0)=0$ and $C(t)/t\to\infty$ as $t\to\infty$. Let $n\ge1$. Agents have weakly increasing concave utilities $U_i$ with $U_i(0)=0$. For ordered demands $0\le x_1\le\cdots\le x_n$, put $x_0=0$ and
\[t_i=\sum_{j<i}x_j+(n-i+1)x_i,\quad t_0=0,\quad T=t_n=\sum_i x_i.\]
The serial payment is $y_i=\sum_{j\le i}[C(t_j)-C(t_{j-1})]/(n-j+1)$. It is budget balanced, and its own-demand derivative is $C'(t_i)$, including at ties by continuity. In particular, own-demand payments are convex.

Write $E(U)=\sup_{z\in[0,\infty)^n}\{\sum_i U_i(z_i)-C(\sum_i z_i)\}$. The guarantee $\gamma(n,C,\SER)$ is the infimum of equilibrium surplus divided by $E(U)$ over equilibria and utility profiles with $E(U)>0$.

The following version of the linear-utility reduction of \citet[pp.~384--385]{serial} addresses possible flat portions of marginal cost and zero efficient surplus explicitly.
\begin{lemma}[Linear reduction with positive surplus]\label{lin}
For the purpose of proving a lower bound $r\in[0,1]$ on the guarantee, it suffices to prove it for linear utilities with positive efficient surplus. For linear utilities, every ordered demand profile $x$ is an equilibrium for slopes $u_i=C'(t_i)$; its efficient surplus is $D(T)=TC'(T)-C(T)$. Conversely, every linear equilibrium has this efficient surplus and the same equilibrium surplus as these canonical slopes.
\end{lemma}
\begin{proof}
At a given equilibrium choose supporting slopes $u_i=C'(t_i)$ for positive demands; at zero demand choose a nonnegative supporting slope no larger than the own marginal payment (the right derivative of utility suffices). These slopes exist by the one-dimensional optimality conditions. Let $\delta(z)=\sum_i(U_i(z_i)-u_i z_i)$, so $\delta(x)\ge\delta(z)$ for all $z$. Write $S_U,S_u$ for equilibrium surpluses and $E_U,E_u$ for efficient surpluses. Then $S_U=S_u+\delta(x)$ and $E_U\le E_u+\delta(x)$. Since $\delta(x)\ge0$, the desired bound follows from $S_u\ge rE_u$, including when $E_u=0$ (equilibrium surplus is nonnegative by the zero-demand option).

For linear utilities the first-order conditions give $u_i=C'(t_i)$ at positive demands and $u_i\le C'(0)$ at zero demands. Conversely the canonical slopes support any profile by convexity of payments. If $T>0$, the largest slope is $C'(T)$, so maximizing total linear utility at a fixed total demand gives the efficient surplus $TC'(T)-C(T)$ by the supporting-line inequality for $C$. The same conclusion holds at $T=0$, where the efficient surplus is zero. Changing slopes at zero demands to $C'(0)$ leaves both surpluses unchanged.\end{proof}

Set $a_i=t_i-t_{i-1}=(n-i+1)(x_i-x_{i-1})$ and $b_i=C'(t_i)-C'(t_{i-1})$. Every nonnegative partition corresponds to an ordered profile by $x_i=\sum_{j\le i}a_j/(n-j+1)$. For $D(T)>0$, the relative surplus is
\begin{equation}\label{ratio} R_C(a)=1-\frac{\sum_{i<j}\frac{j-i}{n-i+1}a_i b_j}{D(T)}.\end{equation}
Indeed the efficient minus equilibrium surplus is $\sum_i x_i(C'(T)-C'(t_i))$; exchanging the finite sums gives the numerator in \eqref{ratio}. This is equation (11) of \citet{serial}. Lemma~\ref{lin} implies that the guarantee is the infimum of \eqref{ratio} over partitions with $D(T)>0$.
\section{The quadratic benchmark and truncation}
The quadratic benchmark is Proposition 3 of \citet{serial}. We give a direct scalar proof that also supplies the equality partition needed for the convex case.
\begin{lemma}[Quadratic benchmark]\label{quad}
For $C_1(t)=t^2/2$ and $T>0$, $R_{C_1}(a)\ge 1/K_n$, with equality at $x_i=T/[K_n(2(n-i)+1)]$.
\end{lemma}
\begin{proof}
Since $\sum_i x_i t_i=\sum_i(n-i+1)x_i^2+\sum_{j<i}x_ix_j$, subtracting $T^2/2$ gives equilibrium surplus $\frac12\sum_i(2(n-i)+1)x_i^2$. Weighted Cauchy--Schwarz gives $T^2\le K_n\sum_i(2(n-i)+1)x_i^2$. The stated equality profile is ordered and has sum $T$.\end{proof}

Define $\alpha=1-1/K_n$ and, on each nonempty interval $(t_{j-1},t_j)$, define the step function
\[H_a(s)=\sum_{i<j}\frac{j-i}{n-i+1}a_i.\]
Endpoint values are immaterial. The next observation is the main step: this kernel depends only on the preceding intervals, not on the remaining length of the partition.
\begin{lemma}[Cumulative bound]\label{cum}
For every partition and $0\le u\le T$,
\[F_a(u):=\int_0^u(H_a(s)-\alpha s)\,ds\le0.\]
For a quadratic equality partition, $F_a(T)=0$.
\end{lemma}
\begin{proof}
Choose $m$ with $t_{m-1}\le u\le t_m$. Retain $a_i$ for $i<m$, replace $a_m$ by $u-t_{m-1}$, and set later increments to zero. The new partition has total $u$ and its kernel agrees almost everywhere with $H_a$ on $[0,u]$. Applying Lemma~\ref{quad} and \eqref{ratio} to this partition gives $\int_0^u H_a\le\alpha u^2/2$ (the case $u=0$ is immediate). Equality at $T$ follows from quadratic optimality.\end{proof}
\begin{figure}[ht]\centering
\begin{tikzpicture}[x=7cm,y=9cm]
\draw[->] (0,0)--(1.08,0) node[right]{$s$};\draw[->] (0,0)--(0,.30);
\draw[blue,thick] (0,0)--(.5,0)--(.5,.25)--(1,.25) node[right]{$H_a$};
\draw[dashed,thick] (0,0)--(1,.25) node[above left]{$s/4$};
\draw[dotted] (.5,0)--(.5,.25);\node[below] at (.5,0){$1/2$};\node[below] at (1,0){$1$};
\begin{scope}[yshift=-1.1cm,y=24cm]
\draw[->] (0,0)--(1.08,0) node[right]{$u$};\draw[->] (0,-.04)--(0,.01);
\draw[blue,thick,domain=0:.5,samples=40] plot(\x,{-\x*\x/8});
\draw[blue,thick,domain=.5:1,samples=40] plot(\x,{-(1-\x)*(1-\x)/8});
\node[below] at (.5,-.03125){$-1/32$};\node[above] at (.78,0){$F_a(u)$};
\end{scope}\end{tikzpicture}
\caption{The optimal two-agent partition ($T=1$). The cumulative difference is nonpositive everywhere and vanishes at the right endpoint.}\end{figure}
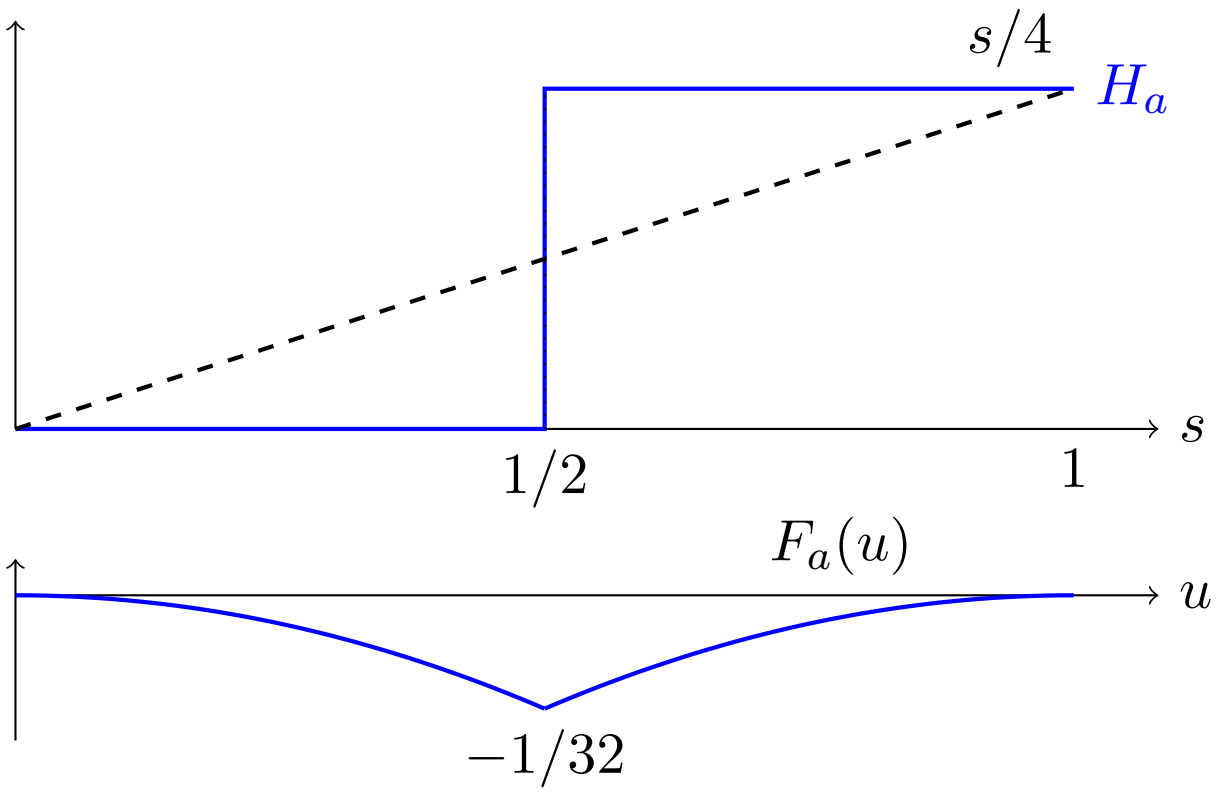
\section{The serial efficiency conjectures}
The cumulative bound transfers the quadratic comparison to monotone curvature through a layer-cake argument.
\begin{theorem}\label{serialmain}
Under the assumptions of the serial model, if $C'$ is concave then $\gamma(n,C,\SER)\ge 1/K_n$. If $C'$ is convex then $\gamma(n,C,\SER)\le 1/K_n$.
\end{theorem}
\begin{proof}
A continuous convex or concave function on $[0,T]$ is absolutely continuous there: it is locally absolutely continuous in the interior, and its monotone one-sided derivative integrates to its endpoint increments by continuity and passage to the endpoints. Thus $C'$ has an integrable derivative $g\ge0$ almost everywhere, with a monotone representative on $(0,T)$. In the concave case $g$ is nonincreasing; in the convex case it is nondecreasing. We have $b_j=\int_{t_{j-1}}^{t_j}g(s)\,ds$ and $D(T)=\int_0^T sg(s)\,ds$ by integration by parts. Hence
\[R_C(a)=1-\frac{\int_0^T H_a(s)g(s)\,ds}{\int_0^T sg(s)\,ds}.\]
Let $f=H_a-\alpha s$. The layer-cake identity and Fubini give
\[\int_0^T f(s)g(s)\,ds=\int_0^\infty\int_{\{s:g(s)>v\}}f(s)\,ds\,dv.\]
The interchange is justified because $f$ is bounded and $g$ integrable. If $g$ is nonincreasing, each superlevel set is an initial interval up to endpoints, so its inner integral is $F_a(u)\le0$ by Lemma~\ref{cum}. Therefore every admissible ratio is at least $1-\alpha$.

If $g$ is nondecreasing, choose $T$ with $D(T)>0$ (such a $T$ exists by superlinear growth), and take the quadratic equality partition at that total. Each superlevel set is a terminal interval, with inner integral $F_a(T)-F_a(u)=-F_a(u)\ge0$. This particular ratio is at most $1-\alpha$. Taking the infimum proves the second claim.\end{proof}
The two comparisons also identify the sharp extremal guarantees over the respective curvature classes.
\begin{corollary}Over costs with concave marginal cost the infimum of the guarantee is $1/K_n$; over costs with convex marginal cost its supremum is $1/K_n$. Both bounds are attained by quadratic costs.\end{corollary}
\begin{proof}Apply Theorem~\ref{serialmain} and Lemma~\ref{quad}.\end{proof}
\subsection{Implications for serial cost sharing}
The quadratic benchmark is therefore a sharp boundary between the two curvature classes in the sense of these extremal comparisons. For concave marginal costs, the lower bound is asymptotic to $2/\log n$, without a positive lower bound on elasticity. For convex marginal costs the theorem gives an upper, not a lower, bound; it does not assert a uniform asymptotic equivalence. The result concerns the serial mechanism and does not resolve the optimal-mechanism problem in Section 7 of \citet{serial}.
\section{Residual-star cost sharing: mechanism and results}
The serial rule illustrates how budget balance can coexist with a loss of efficiency. We now turn to a mechanism designed to achieve efficient demands, and ask whether its payments also respect participation and the ordering of demands.

Let $N=[n]=\{1,\ldots,n\}$, $n\ge2$, and $x_i\ge0$ be individual demands. Write $x_S=\sum_{i\in S}x_i$, with $x_\varnothing=0$. For a continuously differentiable, convex, weakly increasing cost $C$ with $C(0)=0$, the residual-star charge (equation (11) of \citealp{moulin}) is
\[
 y_i^*=C(x_N)-(n-1)\sum_{S\subseteq N\setminus\{i\}}\frac{(-1)^{n-1-|S|}}{n-|S|}C(x_S).
\]
A negative charge is a subsidy. Voluntary participation (VP) requires nonnegative equilibrium utility for every agent with concave nondecreasing valuation $v_i$ normalized by $v_i(0)=0$. As \citet{moulin} shows, for this mechanism it is equivalent to $x_i=0\Rightarrow y_i^*\le0$: choosing zero demand guarantees nonnegative utility, and necessity follows by choosing linear valuations of slope $C'(x_N)$ for the other agents and zero valuation for the inactive agent. Ranking (RKG) requires $x_i\le x_j\Rightarrow y_i^*\le y_j^*$ at every demand profile. The residual-star rule is residually efficient: the demand game has total surplus $\sum_i v_i(x_i)-C(x_N)$ as a potential, and differentiability of $C$ and concavity of valuations ensure that every Nash equilibrium maximizes this potential \citep[Proposition 1]{moulin}.

To establish VP and RKG, we first address an independent mathematical question posed three years earlier. Its resolution supplies the participation inequality, while a shifted version also helps establish ranking.
\section{The alternating subset-sum inequality}
\subsection{Moulin's original problem (11269(c))}
For $n\ge1$, let $a_i\ge0$, $a_S=\sum_{i\in S}a_i$, and $A=a_{[n]}$. For $1\le k\le n$ and $p\ge1$, write
\[
 A(k,p)=\sum_{\substack{S\subseteq[n]\\ |S|=k}}a_S^p.
\]
Problem 11269, proposed by Moulin in 2007, asks in part (a) for the inequality
\begin{equation}\label{original}
 \frac{A(n,p)}{n}\le\sum_{k=0}^{n-1}\frac{(-1)^k A(n-k,p)}{k+1}.
\end{equation}
The published solution establishes this for $p\ge n-1$ or positive integer $p$. Part (c) asks whether \eqref{original} also holds for noninteger $1<p<n-1$. The editorial comment on p.~573 of \citet{monthly} records that no solution to part (c) was available. We answer this question affirmatively below. Part (b), which concerns an upper bound, is not addressed here.

\subsection{A stronger inequality with a shift}
Rather than proving \eqref{original} directly, we retain a nonnegative translation parameter. This makes induction on the exponent possible and provides the translated powers needed for the economic application. Define
\[
 L_n(f)=\sum_{S\subseteq[n]}\frac{(-1)^{n-|S|}}{n+1-|S|}f(a_S)-\frac{f(A)}n.
\]
\begin{theorem}\label{shift}For every $n\ge1$, $b\ge0$ and $p\ge1$, $L_n((b+x)^p-b^p)\ge0$.\end{theorem}
\begin{proof}[Proof of Theorem~\ref{shift}]
\subsection{The initial exponent range}
We first treat the range where higher derivatives of fractional powers can change sign. An exponential representation replaces those derivative signs by coefficients indexed by the number of arrivals.
The case $n=1$ is equality. Also $L_n(x)=0$: the coefficient of each $a_i$ in the subset sum is $\int_0^1(1-u)^{n-1}du=1/n$. Thus $p=1$ is settled. For $1<p<2$, integration by parts twice gives
\[
 x^p=\frac1{\Gamma(-p)}\int_0^\infty(e^{-tx}-1+tx)t^{-p-1}\,dt.
\]
Indeed the integral equals $x^p\Gamma(2-p)/(p(p-1))$; the boundary terms vanish by the quadratic behavior at zero and linear growth at infinity. Subtracting the formula at $b$ from that at $b+x$, and using $L_n(x)=0$, gives
\begin{equation}\label{rep}
 L_n((b+x)^p-b^p)=\frac1{\Gamma(-p)}\int_0^\infty e^{-bt}L_n(e^{-tx}-1)t^{-p-1}\,dt.
\end{equation}
Here $\Gamma(-p)>0$. All original integrals converge absolutely; the transformed integrand is $O(t^{1-p})$ at zero and $O(t^{-p-1})$ at infinity. By continuity we may assume all $a_i>0$.

\subsubsection{An arrival representation}
The Laplace formula reduces the problem to a signed sum of exponentials. Interpreting each exponential as a survival probability allows us to group the terms by the number of arrivals and isolate the only potentially negative coefficient.

Let $X_i$ be independent exponential variables with rates $a_i$, and $M(t)=\#\{i:X_i\le t\}$. Then $e^{-ta_S}$ is the probability that no member of $S$ has arrived. For a fixed arrival set of size $m$, the weighted sum over subsets disjoint from it equals
\[
 \sum_{j=0}^{n-m}\binom{n-m}{j}\frac{(-1)^{n-j}}{n+1-j}
 =(-1)^m\int_0^1u^m(1-u)^{n-m}du
 =\frac{(-1)^m}{(n+1)\binom nm}.
\]
The sum of all subset weights is $1/(n+1)$. Subtracting the constant and the full-set contribution therefore yields
\begin{equation}\label{arrival}
 n(n+1)L_n(e^{-tx}-1)=\mathbb E[c_{M(t)}],\quad
 c_0=0,\quad c_m=1+\frac{(-1)^m n}{\binom nm}\ (m\ge1).
\end{equation}
In particular $c_1=0$, and $c_m\ge0$ for $1\le m<n$, since $\binom nm\ge n$. For even $n$ the terminal coefficient is positive, so \eqref{rep} is nonnegative. Odd $n$ requires a quantitative comparison: $c_n=-(n-1)$.

\subsubsection{Comparing successive arrival times}
To control the negative terminal coefficient, we compare its integrated weight with the weights of earlier arrivals. The following quantities make that comparison precise.

Write $T_m$ for the $m$th arrival and define, for $m\ge2$,
\[
 J_m=\mathbb E\int_{T_m}^\infty e^{-bt}t^{-p-1}\,dt.
\]
Conditional on the full arrival order, the spacings are independent exponentials with rates $r_1\ge\cdots\ge r_n>0$, the sums of the remaining rates. This follows from the joint density of the first waiting time and winning index, $a_i e^{-r_1t}$, followed by memorylessness; iteration factors the joint density of the order and spacings. In the next calculation $J_m$ denotes its conditional value. Define $q_i(s)=r_i/(r_i+s)$ and $Q_m(s)=\prod_{i=1}^m q_i(s)$. By the gamma integral and Tonelli's theorem,
\begin{equation}\label{lap}
 \Gamma(p+1)J_m=\int_b^\infty \frac{(s-b)^p}{s}Q_m(s)\,ds.
\end{equation}
Indeed $e^{-bt}t^{-p-1}=\Gamma(p+1)^{-1}\int_b^\infty(s-b)^p e^{-st}ds$. Integrating in $t$ first and taking expectations gives \eqref{lap}. The integral is finite: at infinity its integrand is $O(s^{p-1-m})$, and at zero when $b=0$ it is $O(s^{p-1})$.
The decreasing sequence of remaining rates yields the following estimate, which will compensate for the adverse terminal coefficient.
\begin{lemma}For $2\le m<n$, $mJ_{m+1}\le(m-p)J_m$.
\end{lemma}
\begin{proof}[Proof of the lemma]Since $-sQ_m'(s)=Q_m(s)\sum_{i=1}^m(1-q_i(s))$, integration by parts gives
\begin{align*}
 \int_b^\infty\frac{(s-b)^p}{s}Q_m(s)\sum_{i=1}^m(1-q_i(s))ds
 &=p\int_b^\infty(s-b)^{p-1}Q_m(s)ds\\
 &\ge p\Gamma(p+1)J_m.
\end{align*}
The boundary term $(s-b)^pQ_m(s)$ vanishes at both ends, since $m>p$. The derivative integral converges by the same bounds as above. Because $q_{m+1}\le q_i$ for $i\le m$, we have $mq_{m+1}+\sum_i(1-q_i)\le m$. Multiplying by the nonnegative weight in \eqref{lap} and integrating proves the claim conditionally. Averaging over orders proves it unconditionally.
\end{proof}
\subsubsection{Closing the odd-dimensional case}
The lemma implies $J_{m+1}\le (m-1)J_m/m$. Iterating gives $J_m\ge(n-1)J_n/(m-1)$ and hence
\[
 J_m-J_{m+1}\ge\frac{n-1}{m(m-1)}J_n.
\]
The exact cancellation needed here is
\begin{equation}\label{cancel}
 \sum_{m=2}^{n-1}\frac{c_m}{m(m-1)}=1\qquad(n\ge3\text{ odd}).
\end{equation}
To verify it, the nonalternating sum is $1-1/(n-1)$. The alternating sum is, by the beta integral,
\begin{align*}
 \sum_{m=2}^{n-1}\frac{(-1)^m n}{m(m-1)\binom nm}
 &=\int_0^1\sum_{m=2}^{n-1}(-1)^m u^{m-2}(1-u)^{n-m}du\\
 &=\int_0^1(1-u)\big((1-u)^{n-2}+u^{n-2}\big)du\\
 &=\frac1n+\frac1{n(n-1)}=\frac1{n-1}.
\end{align*}
The second equality is the finite geometric sum for odd $n$. Now integrate \eqref{arrival}, partitioning the time axis at the arrival times. Since $c_0=c_1=0$ and all $J_m$ for $m\ge2$ are finite, this gives
\[
 \sum_{m=2}^{n-1}c_m(J_m-J_{m+1})-(n-1)J_n\ge0
\]
by \eqref{cancel}. Together with \eqref{rep}, this proves the shifted theorem for $1\le p<2$ in every dimension.
\subsection{Extension to all exponents}
The fractional base range is now established in every dimension. The translation parameter retained in the theorem is what permits differentiation to reduce the remaining exponents to this base range.

Suppose the shifted theorem holds for exponent $p\ge1$ in every dimension. Set $h(x)=(p+1)(b+x)^p$ and $D=L_n((b+x)^{p+1}-b^{p+1})$. For $n\ge2$, differentiation in $a_i$ gives
\[
 \partial_i D=\sum_{S\subseteq[n]\setminus\{i\}}
 \frac{(-1)^{n-1-|S|}}{n-|S|}h(a_i+a_S)-\frac{h(A)}n.
\]
The sum of the displayed weights is $1/n$, by integrating $(1-u)^{n-1}$ on $[0,1]$. Applying the induction hypothesis in dimension $n-1$ with shift $b+a_i$ to the centered function $h(a_i+x)-h(a_i)$ yields
\[
 \partial_iD\ge\frac{h(A)-h(a_i)}{n-1}+\frac{h(a_i)}n-\frac{h(A)}n
 =\frac{h(A)-h(a_i)}{n(n-1)}\ge0.
\]
As $D=0$ at the origin, coordinatewise monotonicity proves the assertion at exponent $p+1$. The argument applies on the positive orthant and extends to its boundary by continuity. Every real $p\ge1$ is a nonnegative integer plus a number in $[1,2)$, completing the proof.
\end{proof}
The shift can now be removed to recover the original problem.
\begin{corollary}[Resolution of Problem 11269(c)]\label{amm}
Inequality \eqref{original} holds for every $n\ge1$, every nonnegative vector $(a_1,\ldots,a_n)$ and every real $p\ge1$. In particular it holds for noninteger $1<p<n-1$.
\end{corollary}
\begin{proof}
Set $b=0$ in Theorem~\ref{shift}. The empty subset contributes zero because $0^p=0$. Group the remaining terms by their cardinality $n-k$ to obtain exactly \eqref{original}.
\end{proof}
This resolves the mathematical conjecture independently of the cost-sharing model. We next show that its lower bound is precisely the inequality required for voluntary participation.

\section{From the inequality to participation and ranking}
We now return to the charges. For $m\ge0$ and nonnegative $z_1,\ldots,z_m$, write $z_S=\sum_{i\in S}z_i$ and define
\[
 T_m(f)=\sum_{S\subseteq[m]}\frac{(-1)^{m-|S|}}{m+1-|S|}f(z_S).
\]

Ranking requires a different positivity statement because differentiation lowers the exponent by one. In particular, the relevant powers can be concave even though the original cost is convex.
\begin{lemma}\label{positive}For $q>0$ and $u\ge0$, $T_m((u+t)^q)\ge u^q/(m+1)$.\end{lemma}
\begin{proof}For $m=0$ the assertion is immediate. For $q\ge1$, Theorem~\ref{shift} and $T_m(1)=1/(m+1)$ give
\[
T_m((u+t)^q)\ge\frac{(u+z_{[m]})^q-u^q}{m}+\frac{u^q}{m+1}\ge\frac{u^q}{m+1}.
\]
For $0<q<1$, integration by parts yields
\[
x^q=\frac{q}{\Gamma(1-q)}\int_0^\infty(1-e^{-sx})s^{-q-1}\,ds.
\]
The integral converges at zero by $1-e^{-sx}=O(s)$ and at infinity by boundedness. Expanding a product and integrating each monomial gives
\[
T_m(e^{-st})=\int_0^1\prod_{i=1}^m(e^{-sz_i}-v)\,dv.
\]
The function $H(r)=\int_0^1\prod_i(r_i-v)\,dv$ is affine in each coordinate separately on $[0,1]^m$. Successive interpolation in each coordinate expresses it as a convex combination of vertex values. At a vertex with $k$ zeros its value is
\[
(-1)^k\int_0^1v^k(1-v)^{m-k}\,dv=\frac{(-1)^k}{(m+1)\binom mk}\le\frac1{m+1}.
\]
Thus $T_m(e^{-st})\le1/(m+1)=T_m(1)$. Consequently $T_m(1-e^{-st})\ge0$. Since $(u+t)^q-u^q$ has integral representation with integrand $e^{-su}(1-e^{-st})$, applying the finite linear operator to that representation gives the stronger bound $T_m((u+t)^q)\ge u^q/(m+1)$.
\end{proof}
The auxiliary inequalities are now in place, so we can state and prove the economic result in full.
\begin{theorem}\label{main}For $C(t)=t^p$, $p>1$, the residual-star mechanism satisfies VP and RKG for every $n\ge2$. Moreover, if $x_i\le x_j$, then $y_j^*-y_i^*\ge x_j^p-x_i^p$.
\end{theorem}
\begin{proof}
\emph{Voluntary participation.} If $x_i=0$, apply Corollary~\ref{amm} with $m=n-1$ and the other agents' demands. Then $T_m(t^p)\ge x_N^p/m$, and hence $y_i^*\le0$. This proves VP.

\emph{Ranking and quantitative bound.} Fix distinct agents with $a=x_i\le x_j=b$, and let the remaining $m=n-2$ demands be $z$. In the two charge sums, terms containing neither distinguished agent cancel. Terms containing the other distinguished agent have coefficient $(-1)^{m-|S|}/(m+1-|S|)$. By Lemma~\ref{positive},
\begin{align*}
y_j^*-y_i^*&=(n-1)T_m((t+b)^p-(t+a)^p)\\
&=p(n-1)\int_a^b T_m((t+u)^{p-1})\,du\\
&\ge \frac{p(n-1)}{m+1}\int_a^b u^{p-1}\,du\\
&=b^p-a^p\ge0.
\end{align*}
The interchange is a finite sum, and $m+1=n-1$. This proves both ranking and its quantitative strengthening.
\end{proof}
The quantitative ranking bound is sharp for every $n$: when all demands other than $x_i$ and $x_j$ are zero, $T_{n-2}$ evaluates any function at zero and divides by $n-1$, so that equality holds in the payment-gap inequality. The power-cost result also applies to technologies assembled from several power components, because the payment rule is linear in the cost function.
\begin{corollary}VP and RKG hold for $C(a)=\sum_{k=1}^K\lambda_k a^{p_k}$ with $K\ge1$, $\lambda_k>0$ and $p_k>1$.\end{corollary}
\begin{proof}The charges are linear in $C$, and both properties are linear inequalities in the charges.\end{proof}
\section{Economic interpretation}
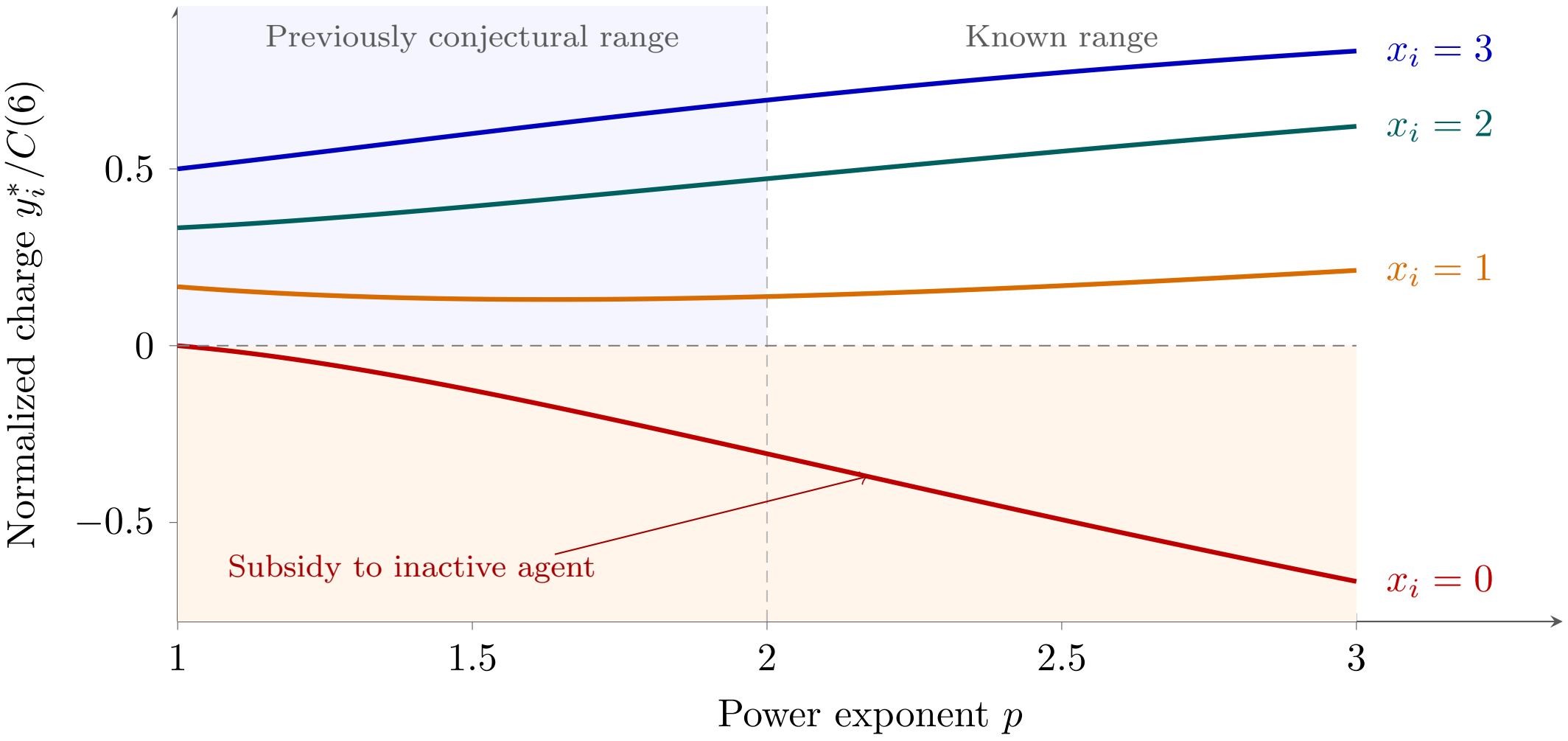
\begin{figure}[H]
\centering
\begin{tikzpicture}
\begin{axis}[width=.91\linewidth,height=7.1cm,xlabel={Power exponent $p$},ylabel={Normalized charge $y_i^*/C(6)$},xmin=1,xmax=3.35,ymin=-.78,ymax=.96,xtick={1,1.5,2,2.5,3},ytick={-.5,0,.5},axis lines=left,axis line style={black!65},tick style={black!65},tick label style={font=\small},label style={font=\small},clip=false]
\path[fill=orange!8] (axis cs:1,-.78) rectangle (axis cs:3,0);
\path[fill=blue!4] (axis cs:1,0) rectangle (axis cs:2,.96);
\draw[gray!55,densely dashed] (axis cs:2,-.78)--(axis cs:2,.96);
\node[font=\scriptsize,text=black!65,anchor=north] at (axis cs:1.5,.95) {Previously conjectural range};
\node[font=\scriptsize,text=black!65,anchor=north] at (axis cs:2.5,.95) {Known range};
\addplot[very thick,red!75!black] coordinates {(1.000,0.0000000) (1.025,-0.0037334) (1.050,-0.0078299) (1.075,-0.0122714) (1.100,-0.0170402) (1.125,-0.0221198) (1.150,-0.0274940) (1.175,-0.0331475) (1.200,-0.0390655) (1.225,-0.0452340) (1.250,-0.0516395) (1.275,-0.0582689) (1.300,-0.0651100) (1.325,-0.0721507) (1.350,-0.0793797) (1.375,-0.0867862) (1.400,-0.0943597) (1.425,-0.1020901) (1.450,-0.1099679) (1.475,-0.1179840) (1.500,-0.1261295) (1.525,-0.1343961) (1.550,-0.1427756) (1.575,-0.1512605) (1.600,-0.1598432) (1.625,-0.1685169) (1.650,-0.1772746) (1.675,-0.1861099) (1.700,-0.1950167) (1.725,-0.2039890) (1.750,-0.2130212) (1.775,-0.2221079) (1.800,-0.2312439) (1.825,-0.2404242) (1.850,-0.2496441) (1.875,-0.2588991) (1.900,-0.2681848) (1.925,-0.2774972) (1.950,-0.2868323) (1.975,-0.2961862) (2.000,-0.3055556) (2.025,-0.3149368) (2.050,-0.3243266) (2.075,-0.3337219) (2.100,-0.3431196) (2.125,-0.3525171) (2.150,-0.3619114) (2.175,-0.3713002) (2.200,-0.3806808) (2.225,-0.3900509) (2.250,-0.3994083) (2.275,-0.4087509) (2.300,-0.4180766) (2.325,-0.4273836) (2.350,-0.4366700) (2.375,-0.4459339) (2.400,-0.4551739) (2.425,-0.4643883) (2.450,-0.4735757) (2.475,-0.4827346) (2.500,-0.4918636) (2.525,-0.5009616) (2.550,-0.5100273) (2.575,-0.5190596) (2.600,-0.5280575) (2.625,-0.5370198) (2.650,-0.5459457) (2.675,-0.5548343) (2.700,-0.5636846) (2.725,-0.5724960) (2.750,-0.5812677) (2.775,-0.5899990) (2.800,-0.5986892) (2.825,-0.6073376) (2.850,-0.6159439) (2.875,-0.6245073) (2.900,-0.6330275) (2.925,-0.6415039) (2.950,-0.6499362) (2.975,-0.6583239) (3.000,-0.6666667)};\node[anchor=west,font=\small,text=red!75!black] at (axis cs:3.025,-0.6666667) {$x_i=0$};
\addplot[very thick,orange!85!black] coordinates {(1.000,0.1666667) (1.025,0.1635411) (1.050,0.1605859) (1.075,0.1577964) (1.100,0.1551684) (1.125,0.1526975) (1.150,0.1503797) (1.175,0.1482110) (1.200,0.1461873) (1.225,0.1443048) (1.250,0.1425599) (1.275,0.1409488) (1.300,0.1394680) (1.325,0.1381140) (1.350,0.1368835) (1.375,0.1357731) (1.400,0.1347796) (1.425,0.1338999) (1.450,0.1331309) (1.475,0.1324696) (1.500,0.1319131) (1.525,0.1314586) (1.550,0.1311032) (1.575,0.1308444) (1.600,0.1306795) (1.625,0.1306058) (1.650,0.1306209) (1.675,0.1307224) (1.700,0.1309078) (1.725,0.1311748) (1.750,0.1315212) (1.775,0.1319447) (1.800,0.1324432) (1.825,0.1330146) (1.850,0.1336569) (1.875,0.1343679) (1.900,0.1351458) (1.925,0.1359887) (1.950,0.1368947) (1.975,0.1378621) (2.000,0.1388889) (2.025,0.1399735) (2.050,0.1411143) (2.075,0.1423095) (2.100,0.1435577) (2.125,0.1448571) (2.150,0.1462064) (2.175,0.1476039) (2.200,0.1490484) (2.225,0.1505383) (2.250,0.1520722) (2.275,0.1536489) (2.300,0.1552671) (2.325,0.1569253) (2.350,0.1586225) (2.375,0.1603573) (2.400,0.1621286) (2.425,0.1639353) (2.450,0.1657762) (2.475,0.1676501) (2.500,0.1695561) (2.525,0.1714931) (2.550,0.1734601) (2.575,0.1754560) (2.600,0.1774799) (2.625,0.1795309) (2.650,0.1816079) (2.675,0.1837102) (2.700,0.1858369) (2.725,0.1879870) (2.750,0.1901597) (2.775,0.1923543) (2.800,0.1945700) (2.825,0.1968058) (2.850,0.1990612) (2.875,0.2013354) (2.900,0.2036276) (2.925,0.2059371) (2.950,0.2082633) (2.975,0.2106054) (3.000,0.2129630)};\node[anchor=west,font=\small,text=orange!85!black] at (axis cs:3.025,0.212963) {$x_i=1$};
\addplot[very thick,teal!75!black] coordinates {(1.000,0.3333333) (1.025,0.3354734) (1.050,0.3377455) (1.075,0.3401424) (1.100,0.3426570) (1.125,0.3452828) (1.150,0.3480134) (1.175,0.3508429) (1.200,0.3537653) (1.225,0.3567752) (1.250,0.3598674) (1.275,0.3630366) (1.300,0.3662782) (1.325,0.3695874) (1.350,0.3729599) (1.375,0.3763915) (1.400,0.3798782) (1.425,0.3834160) (1.450,0.3870014) (1.475,0.3906308) (1.500,0.3943008) (1.525,0.3980083) (1.550,0.4017502) (1.575,0.4055236) (1.600,0.4093257) (1.625,0.4131538) (1.650,0.4170055) (1.675,0.4208782) (1.700,0.4247697) (1.725,0.4286777) (1.750,0.4326002) (1.775,0.4365352) (1.800,0.4404807) (1.825,0.4444349) (1.850,0.4483961) (1.875,0.4523626) (1.900,0.4563328) (1.925,0.4603053) (1.950,0.4642786) (1.975,0.4682513) (2.000,0.4722222) (2.025,0.4761900) (2.050,0.4801535) (2.075,0.4841116) (2.100,0.4880633) (2.125,0.4920076) (2.150,0.4959434) (2.175,0.4998699) (2.200,0.5037861) (2.225,0.5076914) (2.250,0.5115849) (2.275,0.5154659) (2.300,0.5193336) (2.325,0.5231875) (2.350,0.5270269) (2.375,0.5308511) (2.400,0.5346597) (2.425,0.5384521) (2.450,0.5422279) (2.475,0.5459864) (2.500,0.5497274) (2.525,0.5534504) (2.550,0.5571549) (2.575,0.5608407) (2.600,0.5645074) (2.625,0.5681547) (2.650,0.5717822) (2.675,0.5753897) (2.700,0.5789770) (2.725,0.5825437) (2.750,0.5860897) (2.775,0.5896147) (2.800,0.5931186) (2.825,0.5966012) (2.850,0.6000623) (2.875,0.6035018) (2.900,0.6069195) (2.925,0.6103153) (2.950,0.6136891) (2.975,0.6170408) (3.000,0.6203704)};\node[anchor=west,font=\small,text=teal!75!black] at (axis cs:3.025,0.6203704) {$x_i=2$};
\addplot[very thick,blue!75!black] coordinates {(1.000,0.5000000) (1.025,0.5047188) (1.050,0.5094985) (1.075,0.5143326) (1.100,0.5192149) (1.125,0.5241395) (1.150,0.5291008) (1.175,0.5340936) (1.200,0.5391129) (1.225,0.5441540) (1.250,0.5492122) (1.275,0.5542835) (1.300,0.5593638) (1.325,0.5644492) (1.350,0.5695363) (1.375,0.5746216) (1.400,0.5797019) (1.425,0.5847742) (1.450,0.5898357) (1.475,0.5948837) (1.500,0.5999156) (1.525,0.6049292) (1.550,0.6099222) (1.575,0.6148925) (1.600,0.6198381) (1.625,0.6247572) (1.650,0.6296482) (1.675,0.6345094) (1.700,0.6393393) (1.725,0.6441365) (1.750,0.6488998) (1.775,0.6536280) (1.800,0.6583200) (1.825,0.6629746) (1.850,0.6675911) (1.875,0.6721685) (1.900,0.6767061) (1.925,0.6812031) (1.950,0.6856589) (1.975,0.6900728) (2.000,0.6944444) (2.025,0.6987732) (2.050,0.7030588) (2.075,0.7073007) (2.100,0.7114986) (2.125,0.7156524) (2.150,0.7197617) (2.175,0.7238264) (2.200,0.7278462) (2.225,0.7318212) (2.250,0.7357511) (2.275,0.7396361) (2.300,0.7434759) (2.325,0.7472708) (2.350,0.7510206) (2.375,0.7547255) (2.400,0.7583856) (2.425,0.7620009) (2.450,0.7655717) (2.475,0.7690980) (2.500,0.7725801) (2.525,0.7760181) (2.550,0.7794123) (2.575,0.7827629) (2.600,0.7860701) (2.625,0.7893343) (2.650,0.7925556) (2.675,0.7957343) (2.700,0.7988708) (2.725,0.8019654) (2.750,0.8050183) (2.775,0.8080299) (2.800,0.8110006) (2.825,0.8139306) (2.850,0.8168204) (2.875,0.8196702) (2.900,0.8224805) (2.925,0.8252516) (2.950,0.8279838) (2.975,0.8306776) (3.000,0.8333333)};\node[anchor=west,font=\small,text=blue!75!black] at (axis cs:3.025,0.8333333) {$x_i=3$};
\addplot[black!50,densely dashed,forget plot] coordinates {(1,0)(3,0)};
\node[font=\scriptsize,text=red!65!black,anchor=west] at (axis cs:1.06,-.63) {Subsidy to inactive agent};
\draw[red!65!black,thin,->] (axis cs:1.64,-.59)--(axis cs:2.17,-.37);
\end{axis}\end{tikzpicture}
\caption{Normalized residual-star charges for demands $(0,1,2,3)$. The inactive agent receives a subsidy for $p>1$ in the displayed range (and pays zero at $p=1$); the ordering of charges follows the ordering of demands. The plotted values illustrate, rather than establish, the theorem.}\label{example}
\end{figure}

The theorem does not require nonnegative charges. Instead, it ensures that inactivity is never penalized and that higher demands are not charged less. Figure~\ref{example} illustrates this distinction in a four-agent economy with demands $(0,1,2,3)$, for which the original sufficient condition $p\ge n-2$ does not cover the full range displayed. Because one demand is zero, the charges sum to total cost by Proposition 3 of \citet{moulin}. The figure shows normalized charges, so comparisons across exponents do not merely reflect the scale of total cost.
The result addresses two specific fairness and participation concerns, not the institutional challenge of preventing entry by agents who seek subsidies without genuine demand. Nor does it establish exact budget balance at all positive demand profiles, or optimality among competing mechanisms. These distinctions matter for applications.
\section{A common curvature representation and comparison}
Having established the economic guarantees separately, we can compare their dependence on technology using a common integral representation. This comparison also identifies a family of nonhomogeneous costs for which the two sets of results apply simultaneously.

Suppose $C'$ is locally absolutely continuous, and write $g=C''$ almost everywhere. Then $C(t)=C'(0)t+\int_0^\infty(t-s)_+g(s)\,ds$, where $v_+=\max(v,0)$. For serial cost sharing, the sign of the difference from the quadratic benchmark at a fixed admissible partition is the opposite of the sign of $\int_0^T(H_a(s)-\alpha s)g(s)\,ds$. For residual-star participation, put $m=n-1$ and use the other agents' demands in $L_m$. Since $L_m$ annihilates linear functions, the inactive agent's subsidy is exactly
\[
-y_i^*=m\int_0^\infty L_m((t-s)_+)g(s)\,ds.
\]
Both representations follow from finite linearity and integration on bounded demand intervals. They do not imply that monotonicity of curvature alone suffices for residual-star participation.

The preceding representation motivates a joint result for nonhomogeneous technologies.
\begin{corollary} For $C(t)=ct+\sum_{k=1}^K\lambda_k[(t+b_k)^{p_k}-b_k^{p_k}]$, where $K\ge1$, $c,b_k\ge0$, $\lambda_k>0$ and $p_k>1$, VP holds and $y_j^*-y_i^*\ge C(x_j)-C(x_i)$ whenever $x_j\ge x_i$. If all $p_k\le2$, the serial guarantee is at least $1/K_n$; if all $p_k\ge2$, it is at most $1/K_n$.\end{corollary}
\begin{proof} The shifted-power theorem establishes VP componentwise, and the linear component has zero inactive charge. For ranking, replace the integration limits $a,b$ by $a+b_k,b+b_k$ for each component; the linear component contributes $c(b-a)$. Consequently $y_j^*-y_i^*\ge C(x_j)-C(x_i)$ whenever $x_j\ge x_i$.

For these technologies, if all exponents are at most two, marginal cost is concave and the serial guarantee is at least $1/K_n$; if all are at least two, marginal cost is convex and the guarantee is at most $1/K_n$. In both cases residual-star participation and ranking hold.\end{proof}
This is a joint comparison, not a claim that one mechanism dominates the other: budget balance and efficiency are different objectives.
\section{Conclusion}
The comparison across technologies clarifies which guarantees are sensitive to curvature and which persist across the two curvature regimes.

The four economic conjectures and the auxiliary combinatorial question are resolved by complementary arguments. The quadratic benchmark separates the two curvature regimes for serial cost sharing, while residual-star participation and ranking persist across both regimes for power costs and their positive shifted mixtures. The stronger ranking inequality quantifies the payment difference. The results remove restrictions on marginal-cost elasticity for the serial comparison and on the real exponent for the residual-star guarantees. In particular, the latter guarantees remain valid for nonhomogeneous positive mixtures of shifted powers. This does not imply that curvature alone guarantees participation for arbitrary convex costs. Entry incentives, budget imbalance at strictly positive demand profiles, and optimal mechanism choice remain distinct questions. These limitations distinguish the properties established here from the broader institutional choice of a cost-sharing rule.
\section*{Declaration of AI assistance}
ChatGPT (OpenAI) was used as a complementary research tool to assist in exploring mathematical arguments, developing proofs, checking selected auxiliary arguments in Lean 4 (not an end-to-end formalization), and improving the presentation of the manuscript. The author takes full responsibility for the content, accuracy, and conclusions of this work.

\clearpage

\appendix
\section{Anatomy of a Proof: Four Conjectures in Cost Sharing}
\noindent\textit{An AI-assisted mathematical investigation of the serial and residual-star mechanisms.}

This appendix reconstructs the mathematical dependencies and research decisions behind both investigations. It is not a chronological transcript or a record of internal AI reasoning. The two investigations address distinct economic guarantees, and the auxiliary Monthly problem supplies a bridge to the second mechanism.
\subsection{Serial cost sharing: identifying the benchmark}
The starting question in \citet{serial}, Remark 2, is whether concavity or convexity of marginal cost determines the direction of the comparison with the quadratic guaranteed-surplus benchmark. The quadratic case is particularly useful because the equilibrium surplus reduces to a weighted sum of squared demands. Weighted Cauchy--Schwarz identifies both the sharp bound and the demand profile attaining it. The equality profile is essential: the convex-marginal-cost conjecture requires an admissible witness, whereas the concave case requires a bound for every profile.

The reduction to linear utilities is a separate economic step. Supporting slopes at an equilibrium preserve the relevant first-order conditions, and the difference between the original utility and its linear support is maximized at the equilibrium demand. This permits transfer of the lower bound to general concave utilities. Flat marginal costs and zero efficient surplus must be treated explicitly rather than dividing by a potentially vanishing denominator.
\subsection{Serial cost sharing: from a terminal bound to a cumulative bound}
The quadratic inequality alone controls an unweighted integral over the entire demand interval. It does not immediately control an integral against nonconstant curvature. The decisive observation is that truncating a demand partition at any intermediate point preserves the kernel on the retained interval. Applying the quadratic inequality to each truncated partition therefore gives a cumulative sign condition at every point.

For decreasing curvature, the superlevel sets are initial intervals, so the layer-cake representation transfers the cumulative sign to the weighted integral. For increasing curvature, the quadratic equality partition has zero terminal cumulative difference; its terminal intervals consequently have the opposite sign. This explains why the same benchmark yields two different directions of comparison. The proof requires neither strict convexity nor a third derivative, and avoids imposing elasticity restrictions.

The main proof checkpoints are the linear-utility reduction, the weighted quadratic inequality, invariance under truncation, and the monotone-weight transfer. These are logical checkpoints rather than claims about the precise chronological order of discovery. 
\subsection{Residual-star: the research question}
This note reconstructs the mathematical search documented in an AI-assisted investigation. It is an account of observable arguments and decisions, not a transcript of internal AI reasoning. After discussing Problem 11269(c), Herv\'e Moulin drew attention to two conjectures in his 2010 paper: voluntary participation (VP) and ranking (RKG) for power costs. The original paper reports 1140 numerical tests with seven agents, performed by Doug Hensley (p.~121 and footnote 12 of \citealp{moulin}), and leaves the general question open.
\subsection{Recognizing a reusable mathematical structure}
The residual-star charge is total cost minus an alternating weighted sum over subsets of the other agents. Setting an agent's demand to zero reveals that VP is precisely the lower bound studied in Problem 11269(c), with one fewer variable. This was the first reduction in the new investigation. It replaced a mechanism-design question with an already developed mathematical argument.

The published solution \cite{monthly} provides the starting point. The earlier argument had required overcoming a sign obstruction: the published finite-difference approach relies on nonnegative derivatives, which fractional powers need not possess at all orders. The exponential representation produces nonnegative coefficients in even dimensions, but an adverse terminal coefficient in odd dimensions. Comparing successive exponential arrival times and using an exact factorial cancellation addresses that obstruction. A shifted version of the inequality permits induction on the exponent. The residual-star manuscript explicitly states the original lower-bound question, proves the shifted theorem in full, and recovers Problem 11269(c) as a separate corollary before applying it to VP. The upper-bound question in part (b) is outside the scope of the investigation.
\subsection{A second reduction: ranking}
Comparing two charges cancels terms involving neither of the two agents. The remaining terms are differences of translated powers. Differentiation reduces ranking to positivity of an alternating subset operator on powers of exponent $q=p-1$. For $q\ge1$, the shifted inequality already supplies the answer. The obstacle is $0<q<1$, where the previous theorem does not apply directly.

The successful route uses the integral representation of concave powers and a multiaffine function on a cube. Its values at vertices are signed beta integrals, each bounded above by $1/(m+1)$. Interpolation extends this bound to the entire cube. This closes the ranking argument without a second arrival-time comparison.
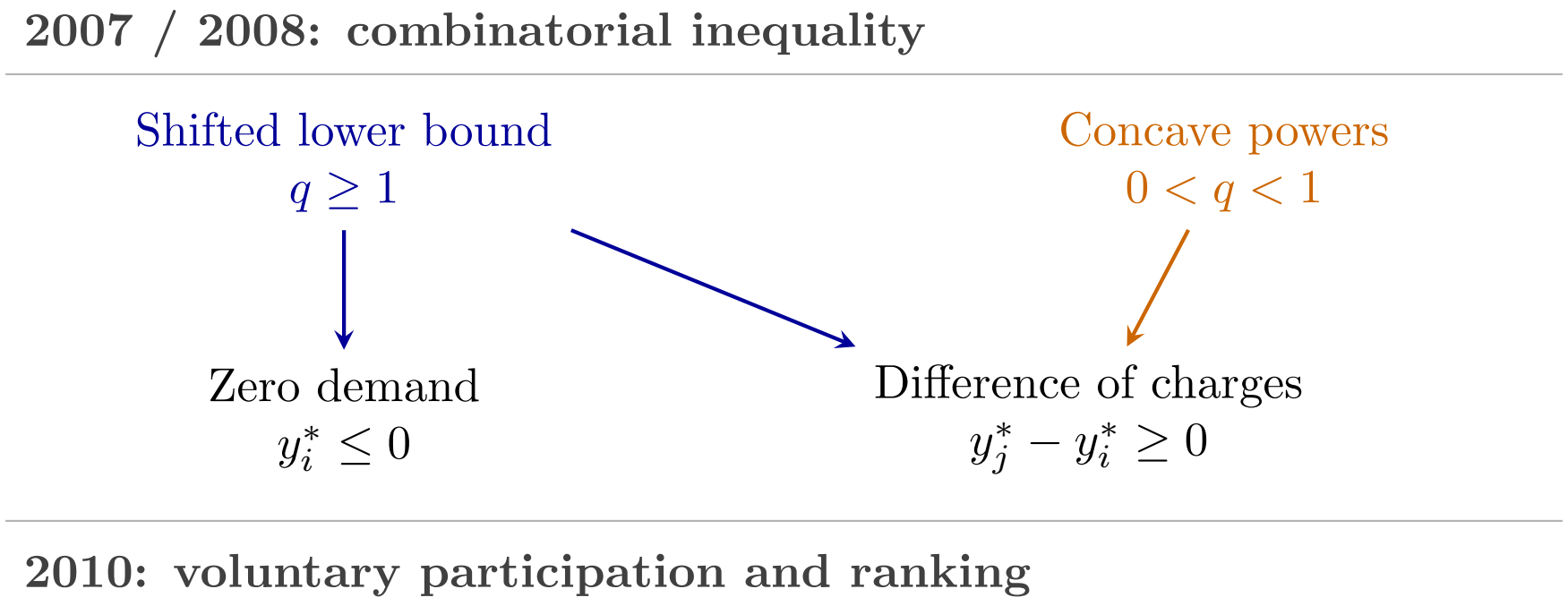
\begin{figure}[ht]\centering
\begin{tikzpicture}[x=1cm,y=1cm,every node/.style={font=\small},>=stealth]
\node[anchor=west,font=\small\bfseries,text=black!75] at (0,4.4) {2007 / 2008: combinatorial inequality};
\draw[black!30] (0,4.1)--(11.5,4.1);
\node[align=center,text=blue!60!black] (shift) at (2.5,3.45) {Shifted lower bound\\$q\ge1$};
\node[align=center,text=orange!80!black] (cube) at (9,3.45) {Concave powers\\$0<q<1$};
\node[align=center] (vp) at (2.5,1.55) {Zero demand\\$y_i^*\le0$};
\node[align=center] (rank) at (8,1.55) {Difference of charges\\$y_j^*-y_i^*\ge0$};
\draw[->,thick,blue!60!black] (shift)--(vp);
\draw[->,thick,blue!60!black] (shift.south east)--(rank.north west);
\draw[->,thick,orange!80!black] (cube)--(rank);
\draw[black!30] (0,.8)--(11.5,.8);
\node[anchor=west,font=\small\bfseries,text=black!75] at (0,.4) {2010: voluntary participation and ranking};
\end{tikzpicture}
\caption{Proof dependencies. Blue denotes reuse of the shifted inequality; orange identifies the additional concave-power argument.}
\end{figure}
\subsection{From proof to economic illustration}
The residual-star manuscript distinguishes the previously conjectural range $1<p<2$ from the known range $p\ge2$ for four agents. The residual-star illustration uses demands $(0,1,2,3)$ and normalizes each charge by total cost $C(6)=6^p$. Direct curve labels identify the agents, and shading distinguishes negative charges from positive ones. The inactive agent's negative charge illustrates voluntary participation, while the ordering of the four curves illustrates ranking. Neither observation is a proof for arbitrary demand profiles or dimensions. The graphical revision changes presentation, not the mathematical argument. The subsidy also raises an institutional question about entry incentives that the two conjectures do not settle.

\subsection{Connecting the two investigations}
The joint manuscript identifies a common representation of economic guarantees as integrals of mechanism-specific kernels against technological curvature. In the serial case, cumulative signs and monotone curvature control the efficiency comparison. In residual-star participation, the kernel comes from an alternating subset operator acting on positive-part functions; its sign after integration is established for shifted powers through a different argument. Ranking uses positivity of a related operator on translated marginal costs. The common representation organizes the results but does not replace these separate positivity proofs.

This distinction prevents an unjustified generalization: the serial curvature comparison alone does not establish residual-star participation for arbitrary convex costs. The joint comparison for positive shifted mixtures of powers follows instead by combining the established results. It is an economic synthesis of the two investigations, not an assertion that the mechanisms are equivalent.
\subsection{A methodological reconstruction: testing intermediate claims}
A useful distinction in proof discovery is between the conjecture itself and a proposed sufficient condition. A failed sufficient condition need not undermine the conjecture. The following examples combine documented obstacles from the research exchange with retrospective calculations intended to make the methodology reproducible. The latter are not presented as experiments performed before the proof.

\paragraph{Start with a solvable benchmark.} In the serial problem, constant curvature removes the weight from the kernel integral. For two agents, $K_2=4/3$ and $\alpha_2=1/4$. With total demand normalized to one, the equality partition has lengths $1/2,1/2$. Its cumulative kernel difference is $-u^2/8$ for $0\le u\le1/2$ and $-(1-u)^2/8$ for $1/2\le u\le1$. This small exact example illustrates a stronger property than the terminal inequality: the cumulative difference never becomes positive. It suggests a precise question to investigate in arbitrary dimension, namely whether the terminal inequality can be applied to a truncated partition. The important methodological move is to turn a pattern in a tractable example into a separately stated lemma, rather than to extrapolate the example itself.

\paragraph{Reject a tempting pointwise comparison.} The same two-agent example shows why one should not simply multiply the quadratic inequality by a variable curvature weight. On the second half of the interval the kernel is $1/4$, whereas the comparison kernel is $u/4$. Their difference is strictly positive for $1/2<u<1$. On the first half the difference is negative. Thus pointwise domination is false even for the equality partition. Cumulative domination, not pointwise domination, is the correct intermediate target. Truncation and monotone integration explain why the weaker property is sufficient.

\paragraph{Exploit a failed sign test in the Monthly problem.} The research exchange explicitly considered the exponential kernel
\[
 K(s)=\int_0^1\prod_{i=1}^n(e^{-sa_i}-v)\,dv
 -\frac{e^{-s\sum_i a_i}}{n}+\frac1{n(n+1)}.
\]
A natural proposal was to prove $K(s)\ge0$ for every $s$. For strictly positive demands and odd $n$, however, its limit as $s\to\infty$ is $-(n-1)/(n(n+1))$. This is an exact counterexample to the proposed intermediate claim, not to the Monthly inequality. Other exploratory reformulations involving a kernel, the three-variable case and entropy did not yield a complete argument in the recovered exchange. The useful next question was whether the negative contribution could be controlled after integration, rather than eliminated pointwise.

\paragraph{Change representation without changing the problem.} Interpreting $e^{-sa_i}$ as a survival probability replaces products by probabilities of independent exponential arrivals. Grouping outcomes by the number of arrivals isolates the adverse coefficient. The ordered arrival spacings have decreasing remaining rates, which permits comparison of integrated tails. The exact factorial cancellation then closes the odd-dimensional case. This is a transferable strategy: identify the smallest signed component that obstructs a proof, and seek a comparison that controls that component rather than bounding every term independently.

\paragraph{Strengthen the induction hypothesis deliberately.} An inequality for unshifted powers alone is not closed under differentiation in a demand coordinate, because the other demands act as a translation. Introducing a nonnegative shift makes the class stable under the operation used in the induction. This is an example of strengthening a theorem for structural reasons, not merely for greater generality. The strengthened statement subsequently becomes useful in ranking as well.

\paragraph{Split at the boundary where the mathematics changes.} Ranking reduces the power exponent from $p$ to $q=p-1$. The shifted theorem covers $q\ge1$, but applying it to $0<q<1$ would be unjustified. The integral representation for concave powers leads instead to a multiaffine polynomial. Because its extrema on a cube occur at vertices, a continuous inequality reduces to finitely many beta-integral evaluations. This illustrates how a change of representation can eliminate a dimension-dependent optimization problem.

\subsection{A reproducible retrospective numerical diagnostic}
The following diagnostic is deliberately distinguished from the original chronology. Take $n=3$ and $a_1=a_2=a_3=1$. Writing $z=e^{-s}$ gives $K(s)=2z^3/3-3z^2/2+z-1/6$. Direct substitution gives the following values (rounded):
\begin{center}
\begin{tabular}{rrr}
$s$ & $z$ & $K(s)$\\\hline
0 & 1 & 0\\
0.5 & 0.606531 & 0.036798\\
1 & 0.367879 & 0.031401\\
2 & 0.135335 & -0.057152\\
$\infty$ & 0 & $-0.166667$
\end{tabular}
\end{center}
The sign change is the diagnostic feature; the exact limiting calculation certifies the failure independently of rounding. In a new problem, a numerical search should record the parameter domain, normalization, precision and smallest observed slack, and should distinguish an apparent violation from a certified counterexample. Here the recovered record does not establish a complete log of original simulations. The 1140 tests reported by Moulin were performed by Doug Hensley, not by us.

\subsection{Lessons for future proof searches}
The case studies suggest a practical workflow: isolate the exact quantifiers; solve a benchmark including its equality cases; test proposed intermediate claims at boundaries and in small dimensions; preserve exact identities when changing representations; strengthen hypotheses only when a proof operation requires it; and audit every transfer back to the original economic statement. Numerical evidence can guide the choice of lemma, but cannot replace its proof. A failed lemma is valuable when it identifies the precise obstruction that the next representation must overcome. The workflow describes observable mathematical techniques and reproducible checks, not private AI reasoning or a guaranteed algorithm for discovering proofs.

\subsection{Human and AI roles}
AI tools assisted the development and exposition of the mathematical arguments. The human-directed investigation selected the problems, requested critical checks and formal verification, ran Lean and reviewed the resulting exposition. The following Lean 4 files contain auxiliary checks: \texttt{MoulinAMM\_All.lean} and \texttt{MoulinResidualStar.lean}. They contain auxiliary algebraic, combinatorial and conditional integral arguments. For example, the former formalizes the abstract exponent-induction step and a finite-interval integral comparison under stated hypotheses, while the latter checks the vertex-interpolation bound and algebraic implications for participation and ranking. The probabilistic representation, the analytic identities and limiting arguments required by the main proofs have not been formally verified end to end in these files. The mathematical proofs in the paper, rather than a complete machine-checked certificate, establish the results.
\clearpage

\end{document}